\documentclass[%
 reprint,
superscriptaddress,
amsmath,amssymb,
aps,
pra,
]{revtex4-1}

\usepackage{graphicx}
\usepackage{dcolumn}
\usepackage{bm}
\usepackage{xcolor}
\usepackage{upgreek}
\usepackage{lineno}
\usepackage{mathtools}
\usepackage{siunitx}
\usepackage[version=3]{mhchem}
\usepackage[colorlinks=true, linkcolor=blue, urlcolor=blue, citecolor=blue, anchorcolor=blue]{hyperref}

\begin{document}

\title{Synthesis of sub-micron spot arrays via the non-paraxial Montgomery effect}

\author{Oscar de Vries}
\affiliation{Harvard John A. Paulson School of Engineering and Applied Sciences, Harvard University, Cambridge, MA 02138, USA}
\affiliation{Department of Applied Physics and Science Education, Eindhoven University of Technology, 5600 MB Eindhoven, The Netherlands}

\author{Sudhanshu Singh}
\affiliation{Department of Electrical and Computer Engineering, University of Utah, Salt Lake City, UT 84112, USA}

\author{Yifan Wang}
\affiliation{Harvard John A. Paulson School of Engineering and Applied Sciences, Harvard University, Cambridge, MA 02138, USA}

\author{Athena Xu}
\affiliation{Harvard John A. Paulson School of Engineering and Applied Sciences, Harvard University, Cambridge, MA 02138, USA}
\affiliation{Department of Electrical and Computer Engineering, University of Waterloo, Waterloo, ON N2L 3G1, Canada}

\author{Davide Cassara}
\affiliation{Harvard John A. Paulson School of Engineering and Applied Sciences, Harvard University, Cambridge, MA 02138, USA}

\author{Alfonso Palmieri}
\affiliation{Harvard John A. Paulson School of Engineering and Applied Sciences, Harvard University, Cambridge, MA 02138, USA}

\author{Layton A. Hall}
\affiliation{Los Alamos National Laboratory, Los Alamos, NM 87545, USA}

\author{Rajesh Menon}
\affiliation{Department of Electrical and Computer Engineering, University of Utah, Salt Lake City, UT 84112, USA}

\author{Ayman F. Abouraddy}
\affiliation{CREOL, The College of Optics \& Photonics, University of Central Florida, Orlando, FL 32816, USA}

\author{Murat Yessenov}
\thanks{Corresponding author: yessenov@seas.harvard.edu}
\affiliation{Harvard John A. Paulson School of Engineering and Applied Sciences, Harvard University, Cambridge, MA 02138, USA}
\affiliation{CREOL, The College of Optics \& Photonics, University of Central Florida, Orlando, FL 32816, USA}

\author{Federico Capasso}
\affiliation{Harvard John A. Paulson School of Engineering and Applied Sciences, Harvard University, Cambridge, MA 02138, USA}

\begin{abstract}
Self-imaging -- lens-less revival of a coherent field at discrete axial planes -- offers a route to three-dimensional light patterning. The Montgomery effect generalizes self-imaging to aperiodic, tightly localized fields by confining the spatial spectrum to components whose axial wavenumbers are equally spaced. Experimental realizations have so far operated at low numerical aperture, where the paraxial square-root law for the spatial frequencies suffices. Here, we show that a paraxially designed Montgomery field fails at high numerical aperture in two distinct ways: its self-imaging period contracts, and it accumulates a residual phase, equivalent to spherical aberration, that restricts the paraxial design to a limited axial distance. Implementing instead the exact self-imaging condition with phase-only flat optics -- dielectric metasurfaces and grayscale multi-level diffractive optics -- we observe axial arrays of 0.8-$\mu$m spots at a numerical aperture of $\approx\!0.29$ revived over more than 50 planes separated by 50~$\mu$m, and of 2.3-$\mu$m spots revived over more than 100 axial planes spanning 120~mm distance. These results establish the non-paraxial Montgomery effect as a design principle for compact multi-plane light patterns, with applications in multi-plane microscopy, three-dimensional optical trapping, additive manufacturing, and laser processing.
\end{abstract}

\maketitle

\section{Introduction}

Self-imaging is an interference phenomenon whereby a coherently structured optical field reproduces itself at discrete distances along its propagation direction without the use of lenses. First observed by Talbot behind a diffraction grating \cite{Talbot36PM} and explained by Rayleigh \cite{Rayleigh1881xxv}, the Talbot effect is now understood in terms of Fresnel images of periodic objects \cite{Winthrop1965JOSA,Berry96JMO} and has been exploited in lithography \cite{Solak2011OE}, wavefront sensing \cite{Du2024PRL}, and passive trap arrays for neutral atoms \cite{Schlosser2023PRL,wen2013AOP}. Temporal and spatiotemporal counterparts have further broadened the family of self-imaging effects \cite{jannson1981JOSA,hall2021APL,Yessenov2020PRLVeiled,Hall2021OL}. However, a field that revives by virtue of its transverse periodicity also distributes its energy periodically across the transverse plane and, in the form of fractional images, throughout the propagation volume -- the Talbot carpet -- rather than concentrating it at well-defined points.

A lesser-known route to self-imaging was identified by Montgomery, who showed that the necessary and sufficient condition for a monochromatic field to revive along its propagation axis is that the axial wavenumbers of all its plane-wave components be equally spaced \cite{Montgomery67JOSA,Montgomery68JOSA}. Because this condition constrains only the axial wavenumbers, the field need not be periodic in the transverse plane. For radially symmetric fields, the spatial spectrum is confined to concentric rings whose radii, in the paraxial regime, scale with the square root of the ring index -- the Montgomery rings -- whereas the Talbot effect corresponds to a sparse subset of these rings \cite{Montgomery67JOSA,lohmann_fractional_2005,Yessenov26Optica}. For the radially symmetric beam, the resulting field can be represented as a coherent superposition of Bessel beams \cite{Durnin87PRL} that concentrates its energy into tightly localized spots recurring at the self-imaging distance $z_{\mathrm{s}}$. Following early demonstrations of Montgomery-type self-imaging with amplitude masks and diffractive elements \cite{indebetouw_polychromatic_1988,Indebetouw1992JOSAA,jahns_montgomery_2003,lohmann_fractional_2005}, the spatially structured Montgomery effect has been demonstrated recently in free space using a programmable hologram \cite{Yessenov26Optica}. In that work, independent control over the self-imaging distance, beam size, and depth of focus (DOF), as well as revivals of structured beams, was presented. The Montgomery pattern was subsequently shown to self-heal behind opaque obstructions up to $\approx\!20$ times larger than its spots \cite{Xu26OL}. Also, it has been shown that exact self-imaging is uniform in a hidden canonical coordinate rather than in the propagation distance itself, and that this freedom can be exploited to realize Talbot carpets whose revival planes accelerate, decelerate, or follow polynomial, exponential, and sinusoidal sequences along the propagation axis \cite{Hall26Optica}. Sampling the angular spectrum in inverse powers of the mode index, in turn, makes each mode rephase with a period that grows as a power of its index \cite{Hall26arXiv}. The first exact revival then occurs at the least common multiple of the occupied mode indices, which yields a multiplicative self-imaging governed by the second Chebyshev function \cite{Hall26arXiv}. Superpositions of equal-frequency Bessel beams with equally spaced axial wavenumbers also underpin frozen waves \cite{ZamboniRached04OE,Vieira12OL} and metasurfaces that structure light along the propagation direction \cite{Dorrah2021NP,dorrah2025rotatum,Dorrah2022Science}.

Axially repeated, tightly localized foci are attractive for simultaneous multi-plane microscopy \cite{Beaulieu2020NatMet}, three-dimensional optical trapping and atom-array architectures \cite{Barredo18Nature,Schlosser2023PRL,Holman26Nature}, and parallel laser nanofabrication \cite{Saha19Science}. Conventionally, spot arrays are produced with phase-only elements for higher efficiency -- spatial light modulators (SLMs), metasurfaces, or diffractive phase plates -- whose performance is largely dictated by their space-bandwidth product (SBP), i.e., the number of independent pixels available \cite{lohmann1996JOSAA}. Axial arrays of foci produced in this manner with multifocal metalenses or three-dimensional Dammann gratings \cite{Yu12AO} require each focal plane to be designed individually, whereas self-imaging yields all its revivals from a single interference condition. The applications above call for sub-micron spots, and hence for a higher numerical aperture (NA) of $\gtrsim\!0.2$ in the visible wavelength, whereas the Montgomery effect has so far been realized only at low NA \cite{jahns_montgomery_2003,Yessenov26Optica}. Bridging this gap raises two challenges.
First, sub-micron spots by themselves do not require a high-NA element, since the field of a low-NA system can be demagnified, which suffices when only a single focal plane is of interest. Self-imaging, however, is valued for its many axial planes, and demagnification by a factor $M$ compresses all axial distances by $M^{2}$ without adding revivals: the number of resolvable axial planes is set by the SBP of the element and cannot be increased by imaging optics. Many planes of sub-micron spots thus require an element with both fine pixels and a large number of them, which flat optics -- metasurfaces \cite{Uu2014NatMat,Khorasaninejad16Science,Dorrah2022Science} and multi-level diffractive (MLD) optics \cite{Banerji19Optica,Meem20Optica} -- naturally provide. Second, the square-root law is only the paraxial limit of the self-imaging condition: in close analogy with the post-paraxial Talbot effect \cite{Ring12JO,hua_talbot_2012}, a paraxially designed Montgomery field, whether synthesized directly or demagnified, does not sustain its self-imaging at high NA.

Here, we extend the Montgomery effect to the non-paraxial regime and synthesize axial arrays of sub-micron spots with flat optics. We first formulate the self-imaging condition without the paraxial approximation and show that a paraxially designed Montgomery field acquires, upon propagation, a phase that contracts the self-imaging period and a residual phase -- equivalent to primary spherical aberration -- that grows from one axial plane to the next. The latter restricts any paraxial design to a propagation distance $z_{\mathrm{par}}\!\approx\!7.7\lambda_{\mathrm{o}}/\mathrm{NA}^{4}$, where $\lambda_{\mathrm{o}}$ is the wavelength, independently of $z_{\mathrm{s}}$; this distance falls below 1~mm at NA~$\approx\!0.3$ ($\lambda_{\mathrm{o}}\!=\!532$~nm). Implementing instead exact self-imaging condition, we design phase-only flat optics in which each Montgomery ring is realized as a conical wave, and we fabricate them on two platforms: TiO$_{2}$ metasurfaces (MS) and grayscale MLD optics \cite{Meem20Optica}. Their SBPs -- $\approx\!7\!\times\!10^{7}$ phase pixels for an MS of $2.5\!\times\!2.5$~mm$^{2}$ with a 300-nm unit cell, and $\approx\!2\!\times\!10^{9}$ pixels for a 2-inch MLD with 1-$\mu$m pixels -- exceed that of the spatial light modulator (SLM) by a few orders of magnitude. Using one-dimensional (1D) designs at NA~$\approx\!0.28$, we compare Talbot, paraxial Montgomery, and non-paraxial Montgomery sampling directly and confirm that only the latter self-images over extended axial distances. In two dimensions (2D), MS with $N\!=\!36$ and $N\!=\!4$ rings produce axial arrays of 0.8--0.9-$\mu$m spots at NA~$\approx\!0.27$--0.29 that revive every 500~$\mu$m or every 50~$\mu$m over more than 3~mm, i.e., more than four times $z_{\mathrm{par}}$. 
Finally, a 2-inch MLD with NA~$=\!0.10$ extends self-imaging of 2.3-$\mu$m spots over more than 100 revivals spanning $\approx\!120$~mm.

\begin{figure*}[t]
  \begin{center}
  \includegraphics[width=12cm]{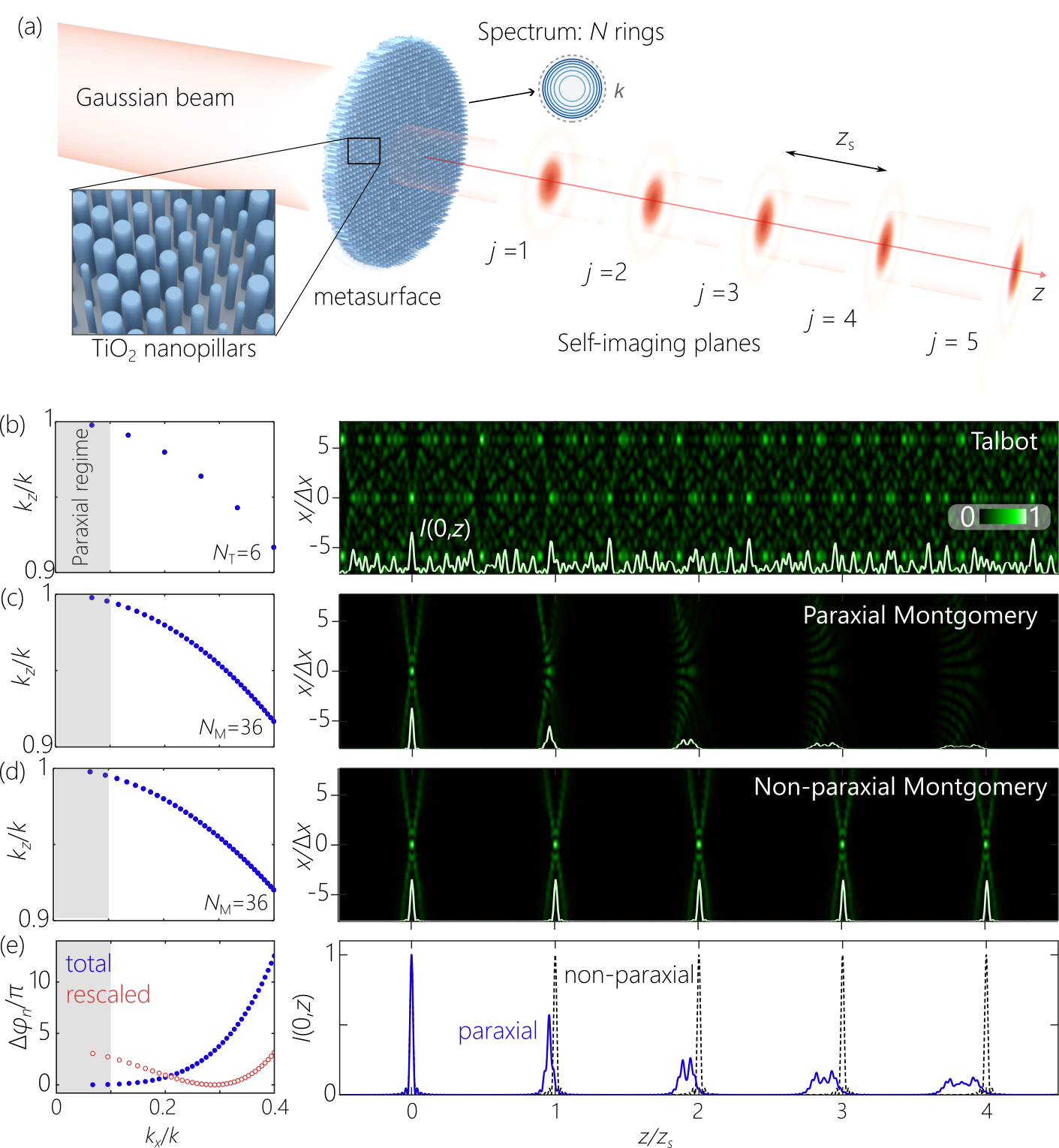}
  \end{center}
  \caption{\textbf{Self-imaging beyond the paraxial regime.} (a) A phase-only flat optic imprints $N$ Montgomery rings onto the spatial spectrum of a collimated beam and synthesizes an axial array of tightly localized spots that revive at the planes $z\!=\!jz_{\mathrm{s}}$. (b-d) Spectral support in the $(k_{x},k_{z})$-plane (left) and calculated intensity carpets $I(x,z)$ (right) for (b) Talbot sampling with $N_{\mathrm{T}}\!=\!6$ orders, (c) paraxial Montgomery sampling, and (d) non-paraxial Montgomery sampling with $N_{\mathrm{M}}\!=\!36$ orders, all spanning NA~$=\!0.4$ for $z_{\mathrm{s}}\!=\!450\lambda_{\mathrm{o}}$. The white curves are the on-axis intensity $I(0,z)$, and the shaded areas mark the paraxial regime, $k_{x}\!\leq\!0.1k_{\mathrm{o}}$ (NA~$\leq\!0.1$). The transverse coordinate is normalized to the FWHM of an Airy peak, $\Delta x\!=\!\lambda_{\mathrm{o}}/2\mathrm{NA}$. (e) Left: phase error $\Delta\phi_{n}$ (Eq.~\ref{Eq:PhaseError}) acquired by each order of the paraxial design at the fourth revival $z\!=\!4z_{\mathrm{s}}$ (filled circles), and the residual after removing the defocus term responsible for the period contraction (open circles). Right: on-axis intensity of the paraxial (solid) and non-paraxial (dashed) Montgomery fields.}
  \label{fig:Concept}
\end{figure*}

\section{Results}
\subsection{Theory}

\subsubsection{Self-imaging condition beyond the paraxial approximation}
Consider a scalar monochromatic field $E(x,z;t)\!=\!e^{i(k_{\mathrm{o}}z-\omega_{\mathrm{o}}t)}\psi(x,z)$ of frequency $\omega_{\mathrm{o}}$  (wavelength $\lambda_{\mathrm{o}}\!=\!2\pi/k_{\mathrm{o}}$) that propagates along $z$ and varies along a single transverse coordinate $x$; the extension to two transverse dimensions follows below. Propagation over a distance $z$ multiplies each plane-wave component of the envelope, with transverse spatial frequency $k_{x}$ and axial wavenumber $k_{z}\!=\!\sqrt{k_{\mathrm{o}}^{2}-k_{x}^{2}}$, by the phase factor $e^{-i(k_{\mathrm{o}}-k_{z})z}$ \cite{GoodmanBook05}. Without any paraxial approximation, $\psi$ therefore revives after a self-imaging distance $z_{\mathrm{s}}$ if its spectrum is discrete and its axial wavenumbers are equally spaced \cite{Montgomery67JOSA,Lohmann06Book} (Supplementary Section~S1):
\begin{equation}\label{Eq:SelfImaging}
k_{z}(n)=k_{\mathrm{o}}-k_{\mathrm{s}}n,\qquad n=0,1,2,\ldots,
\end{equation}
where $k_{\mathrm{s}}\!=\!2\pi/z_{\mathrm{s}}$. The spectral support thus lies at the intersections of the circle $k_{x}^{2}+k_{z}^{2}\!=\!k_{\mathrm{o}}^{2}$ with the equally spaced lines $k_{z}\!=\!k_{\mathrm{o}}-k_{\mathrm{s}}n$ [Fig.~\ref{fig:Concept}(b-d), left], i.e., at the transverse spatial frequencies
\begin{equation}\label{Eq:ExactRings}
k_{x}(n)=\sqrt{k_{\mathrm{o}}^{2}-k_{z}^{2}(n)}=k_{\mathrm{L}}\sqrt{n}\left(1-\frac{n\epsilon}{2}\right)^{1/2},
\end{equation}
where $k_{\mathrm{L}}\!=\!\sqrt{2k_{\mathrm{o}}k_{\mathrm{s}}}$ and $\epsilon\!=\!\lambda_{\mathrm{o}}/z_{\mathrm{s}}$. The $n^{\mathrm{th}}$ order consists of plane waves tilted by $\pm\theta_{n}$ with respect to the $z$-axis, where $\cos{\theta_{n}}\!=\!1-n\epsilon$, so that the product $n\epsilon$ quantifies its degree of non-paraxiality. A system of numerical aperture NA~$=\!\sin{\theta_{N}}$ thus supports $N\!=\!(z_{\mathrm{s}}/\lambda_{\mathrm{o}})(1-\sqrt{1-\mathrm{NA}^{2}})\!\approx\!z_{\mathrm{s}}\mathrm{NA}^{2}/2\lambda_{\mathrm{o}}$ orders. As the self-imaging condition in Eq.~\ref{Eq:SelfImaging} applies to all components polarization components of the electromagnetic field \cite{Turunen93PAO}, the vectorial nature of light affects the structure of the revived spots at high NA \cite{Richards59PRSA}, but not the self-imaging itself.

In the paraxial regime $n\epsilon\!\ll\!1$, Eq.~\ref{Eq:ExactRings} reduces to the square-root law $k_{x}(n)\!\approx\!k_{\mathrm{L}}\sqrt{n}$ of the Montgomery rings \cite{Montgomery67JOSA,Yessenov26Optica}, and the Talbot effect corresponds to the subset $n\!=\!m^{2}$ $(m\in\mathbb{Z}^{+})$ of these orders, i.e. only square numbers in the $n\in\mathbb{Z}^{+}$ set, $k_{x}(m)\!=\!k_{\mathrm{L}}m$, which renders the field periodic in $x$ with period $L\!=\!2\pi/k_{\mathrm{L}}$ and yields the Talbot length $z_{\mathrm{s}}\!=\!2L^{2}/\lambda_{\mathrm{o}}$ \cite{Rayleigh1881xxv,Winthrop1965JOSA}. We therefore distinguish three samplings of the spatial spectrum [Fig.~\ref{fig:Concept}(b-d)]:
\begin{equation}\label{Eq:ThreeSamplings}
k_{x}(n)=\left\{\begin{array}{ll}
k_{\mathrm{L}}m,\ (m\in\mathbb{Z}^{+}) & \text{Talbot};\\
k_{\mathrm{L}}\sqrt{n},\ (n\in\mathbb{Z}^{+}) & \text{paraxial Montgomery};\\
k_{\mathrm{L}}\sqrt{n}\left(1-n\epsilon/2\right)^{1/2}, & \begin{tabular}[t]{@{}l@{}}non-paraxial\\ Montgomery.\end{tabular}
\end{array}\right.
\end{equation}
Only the last sampling satisfies Eq.~\ref{Eq:SelfImaging} exactly, and we refer to self-imaging based on it as the non-paraxial Montgomery effect. The Talbot effect cannot be corrected in the same manner, because an exact axial sampling of the orders $n\!=\!m^{2}$ would not satisfy the transverse periodicity that defines it; beyond the paraxial regime, Talbot revivals are therefore only approximate \cite{Noponen93OC,hua_talbot_2012,Ring12JO} (Supplementary Section~S2).

\begin{figure*}[t]
  \begin{center}
  \includegraphics[width=16.4cm]{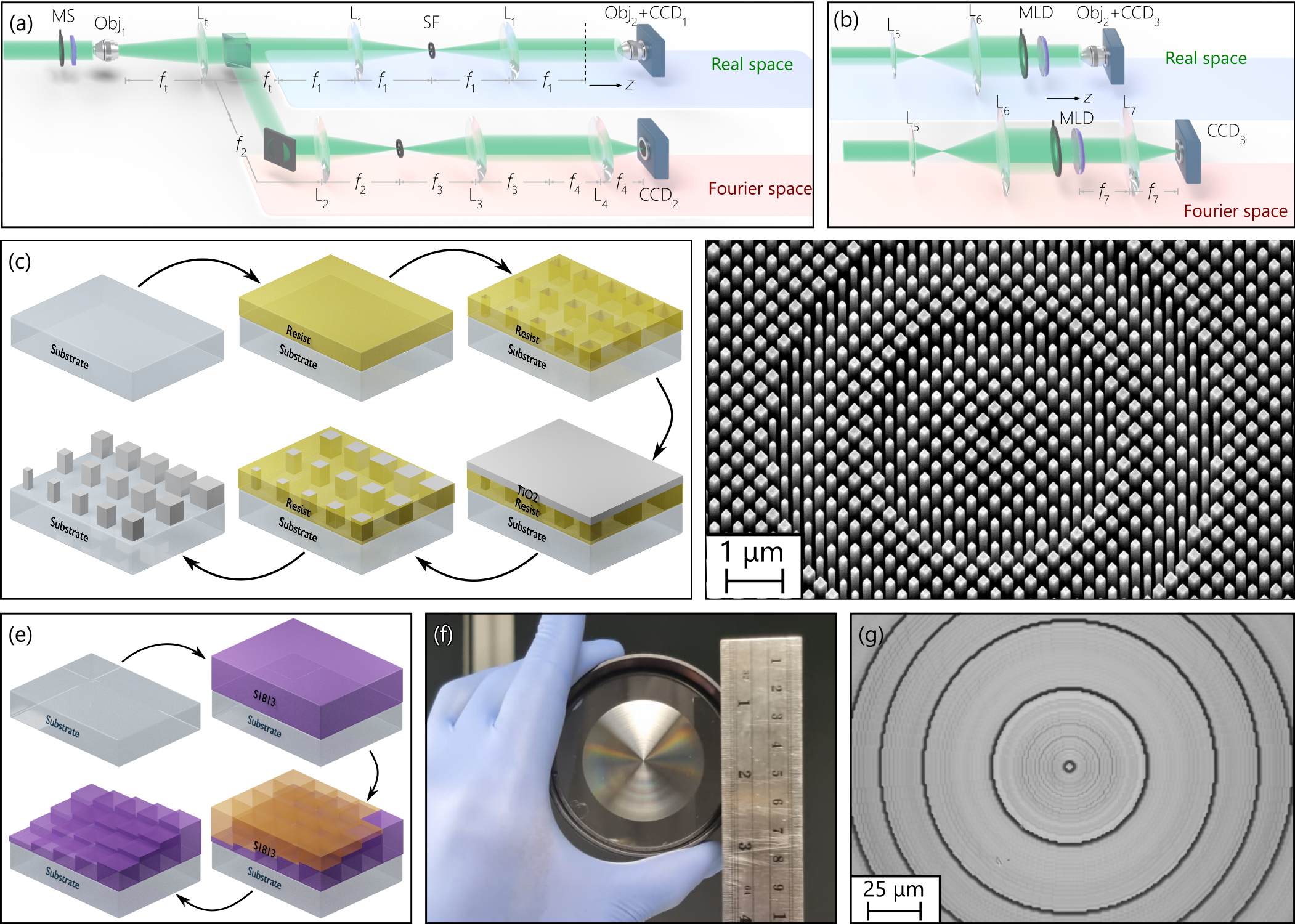}
  \end{center}
  \caption{\textbf{Optical setup for the synthesis and characterization of the sub-micron spot arrays, and fabrication of the flat optics.} (a) Setup for the metasurface (MS)-based synthesis of spot arrays. The MS is imaged by a $10\times$ relay (Objective lens Obj$_{1}$ and tube lens L$_{\mathrm{t}}$), and a beam splitter directs the field into two arms. Real space: a $4f$ system (L$_{1}$) with a spatial filter in its Fourier plane blocks the zeroth diffraction order, and the objective-camera assembly Obj$_{2}$+CCD$_{1}$ is scanned along $z$ to record $I(x,y,z)$. Fourier space: a demagnifying relay (L$_{2}$, L$_{3}$) with a second spatial filter and a Fourier lens (L$_{4}$) image the spatial spectrum onto CCD$_{2}$. (b) Setup for the multi-level diffractive optics (MLD)-based synthesis. After further expansion with a 4-$f$ system(L$_{5}$, L$_{6}$), the spots are characterized in two domains: Real space - Obj$_{2}$+CCD$_{3}$ is scanned along $z$ behind the MLD. Fourier space: the lens L$_{7}$ forms the spatial spectrum on CCD$_{3}$. (c) Fabrication of the TiO$_{2}$ MS: spin-coating of the electron-beam resist, electron-beam lithography and development, TiO$_{2}$ deposition by atomic layer deposition, removal of the TiO$_{2}$ overlayer by reactive-ion etching, and resist removal. (d) SEM image of a 2D MS composed of square TiO$_{2}$ pillars. (e) Fabrication of the MLD: spin-coating of the S1813 photoresist, grayscale laser exposure, and development. (f) Photograph of the 2-inch MLD on a 3-inch glass wafer. (g) Optical micrograph of the MLD surface. Obj: objective; L: lens; CCD: camera.}
  \label{fig:Setup}
\end{figure*}

\begin{figure*}[t]
  \begin{center}
  \includegraphics[width=16.4cm]{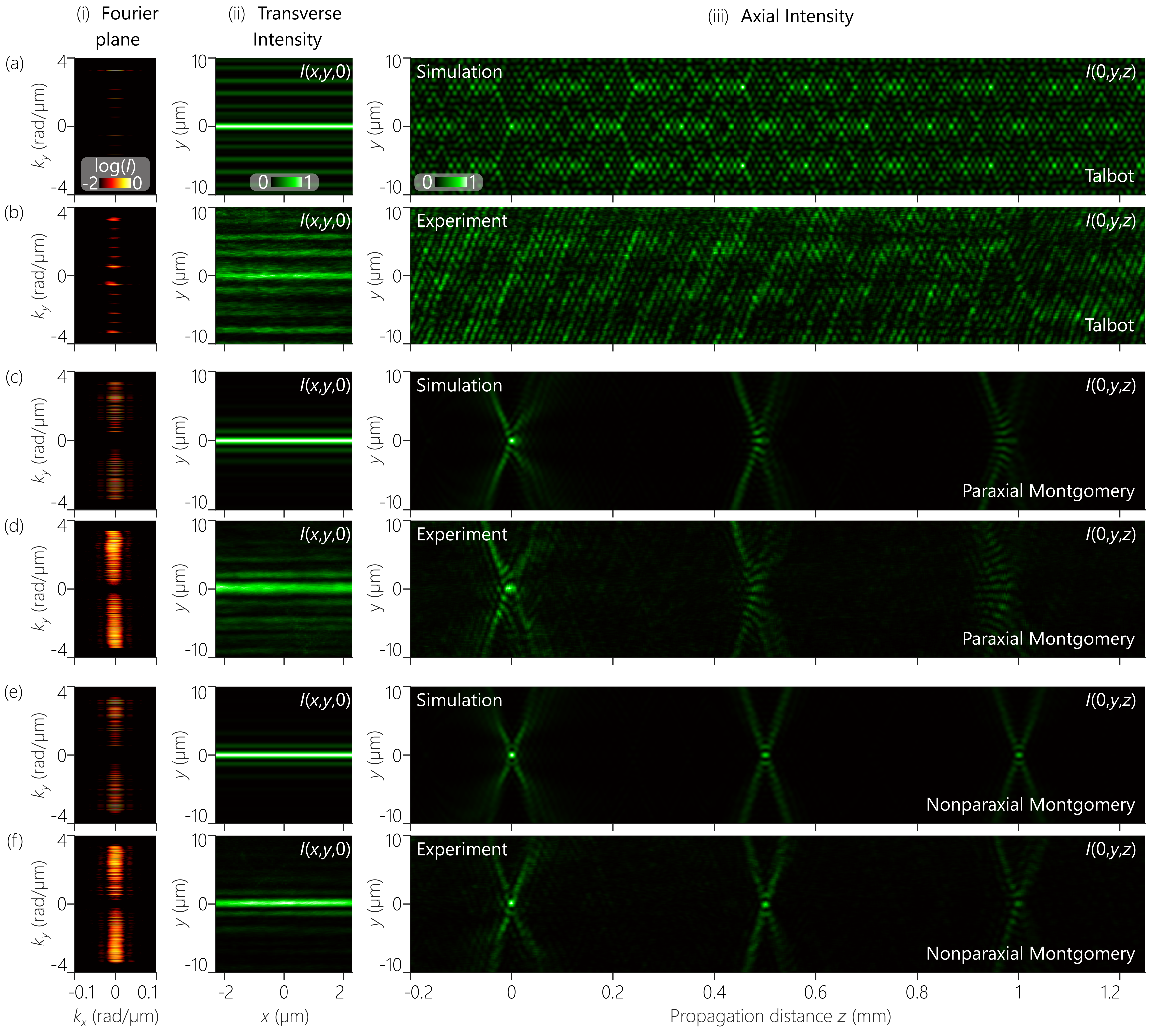}
  \end{center}
  \caption{\textbf{Talbot, paraxial Montgomery, and non-paraxial Montgomery patterns at NA~$\approx\!0.28$.} 1D MS designed for $z_{\mathrm{s}}\!=\!500$~$\mu$m with (a,b) Talbot sampling ($N_{\mathrm{T}}\!=\!6$), (c,d) paraxial Montgomery sampling ($N\!=\!38$), and (e,f) non-paraxial Montgomery sampling ($N\!=\!38$); (a,c,e) simulations and (b,d,f) measurements. Column (i): Fourier-plane intensity (logarithmic scale); column (ii): transverse intensity $I(x,y,0)$ at the reference plane $z\!=\!0$; column (iii): axial intensity $I(0,y,z)$.}
  \label{fig:Samplings1D}
\end{figure*}

\subsubsection{Limits of the paraxial approximation in self-imaging}

For the paraxially designed Montgomery field, $k_{x}(n)\!=\!k_{\mathrm{L}}\sqrt{n}$, $n^{\mathrm{th}}$ spatial frequency $k_x(n)$ acquires the phase error (Supplementary Section~S3)
\begin{equation}\label{Eq:PhaseError}
\begin{split}
\Delta\phi_{n}(z)&=\left[k_{\mathrm{o}}-k_{z}(n)-k_{\mathrm{s}}n\right]z\\
&=\pi\epsilon\frac{z}{z_{\mathrm{s}}}\,n^{2}\left[1+n\epsilon+\mathcal{O}(n^{2}\epsilon^{2})\right],
\end{split}
\end{equation}
which grows linearly with $z$ and is quartic in $k_{x}$ -- the same post-paraxial correction that aberrates the Talbot effect \cite{Ring12JO}. Its leading term comprises two parts. A \textit{defocus term}, linear in $n$, merely contracts the self-imaging period to $z_{\mathrm{s}}'\!\approx\!z_{\mathrm{s}}-\bar{n}\lambda_{\mathrm{o}}$, where $\bar{n}$ is the mean ring index weighted by the amplitudes $a_{n}$ of the orders [$\bar{n}\!=\!(N+1)/2$ for uniform amplitudes], so that each revival advances by $\bar{n}\lambda_{\mathrm{o}}$ with respect to the preceding one. A \textit{spherical-aberration term}, quadratic in $(n-\bar{n})$, cannot be compensated by any axial displacement and progressively lowers the peak intensity of the revivals. Requiring its root-mean-square value to remain below the Mar\'echal limit (peak intensity $\gtrsim\!0.8$) yields the distance over which a paraxial design remains useful:
\begin{equation}\label{Eq:ParaxialLength}
z_{\mathrm{par}}\approx1.9\frac{z_{\mathrm{s}}^{2}}{N^{2}\lambda_{\mathrm{o}}}\approx7.7\frac{\lambda_{\mathrm{o}}}{\mathrm{NA}^{4}}.
\end{equation}
Remarkably, $z_{\mathrm{par}}$ depends only on NA and not on the self-imaging distance: decreasing $z_{\mathrm{s}}$ adds revivals within $z_{\mathrm{par}}$ but does not extend it. For $\lambda_{\mathrm{o}}\!=\!532$~nm, $z_{\mathrm{par}}\!\approx\!40$~mm at NA~$=\!0.1$, but only $\approx\!0.65$~mm at NA~$\approx\!0.28$ and $\approx\!65$~$\mu$m at NA~$=\!0.5$, in agreement with the numerical calculations (Supplementary Table~S1).

\begin{figure*}[t!]
  \begin{center}
  \includegraphics[width=16.4cm]{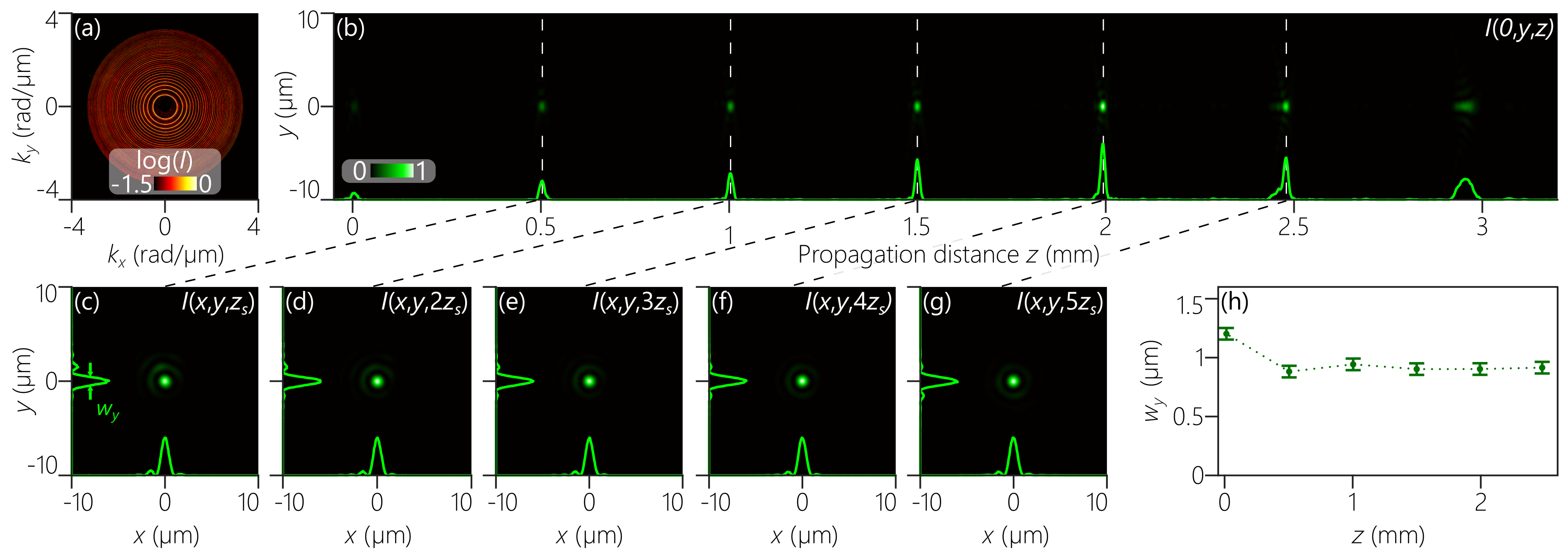}
  \end{center}
  \caption{\textbf{Sub-micron spot array from the MS with $N\!=\!36$ ($z_{\mathrm{s}}\!=\!500$~$\mu$m, NA~$=\!0.27$).} (a) Measured Fourier-plane intensity (logarithmic scale) displaying 36 Montgomery rings. (b) Measured axial intensity $I(0,y,z)$; the green curve is the on-axis intensity, and $z\!=\!0$ lies 0.5~mm behind the MS. (c-g) Transverse intensity $I(x,y,jz_{\mathrm{s}})$ at the planes $j\!=\!1$--5 marked by dashed lines in (b), with line profiles through the spot center. (h) Transverse FWHM $w_{y}$ at the self-imaging planes; error bars are the measurement bounds, and the first plane ($z\!=\!0$) is excluded from the mean values quoted in the text.}
  \label{fig:MS36}
\end{figure*}

Figure~\ref{fig:Concept} illustrates this breakdown for $N\!=\!36$ rings spanning NA~$=\!0.4$. At the fourth revival, the phase error of the outermost ring reaches $\approx\!12.5\pi$, and the residual still spans $\approx\!3\pi$ after removal of the defocus term [Fig.~\ref{fig:Concept}(e)]. The paraxial Montgomery field thus revives at $z\!\approx\!0.96z_{\mathrm{s}}$ with a peak on-axis intensity of only $\approx\!0.57$ and subsequently breaks up into aberrated, cusp-like foci [Fig.~\ref{fig:Concept}(c)], whereas the non-paraxial field revives at every plane $z\!=\!jz_{\mathrm{s}}$ [Fig.~\ref{fig:Concept}(d)], and the Talbot field ($N_{\mathrm{T}}\!=\!6$) distributes its intensity throughout the volume [Fig.~\ref{fig:Concept}(b)].

\subsubsection{Non-paraxial Montgomery field}

When Eq.~\ref{Eq:SelfImaging} is satisfied exactly, the on-axis intensity for uniform amplitudes is the array factor of $N$ equally spaced emitters, with principal maxima at $z\!=\!jz_{\mathrm{s}}$ separated by $N-2$ weak secondary maxima. Equivalently, the field is a periodic train of replicas of a single focus of the full NA (Supplementary Section~S4), which accounts for the X-shaped conical tails between consecutive revivals [Fig.~\ref{fig:Concept}(d)] and sets the DOF, i.e., the axial full width at half maximum (FWHM) of the revivals:
\begin{equation}\label{Eq:DepthOfFocus}
\Delta z\approx0.89\frac{z_{\mathrm{s}}}{N}=0.89\frac{\lambda_{\mathrm{o}}}{1-\sqrt{1-\mathrm{NA}^{2}}}.
\end{equation}
In practice, the field is synthesized from a finite aperture of diameter $D$, and the $n^{\mathrm{th}}$ order reaches the axis only for $z\!<\!D/(2\tan{\theta_{n}})$ \cite{McGloin05CP}, so that revivals with the full NA are available up to
\begin{equation}\label{Eq:MaxRange}
z_{\max}=\frac{D}{2\tan{\theta_{N}}},
\end{equation}
beyond which the outermost orders successively leave the overlap region and the effective NA decreases. For the exact sampling, $z_{\max}$ is the only limit to the number of revivals, whereas a paraxial design is limited to the smaller of $z_{\max}$ and $z_{\mathrm{par}}$.

\begin{figure*}[t!]
  \begin{center}
  \includegraphics[width=16.3cm]{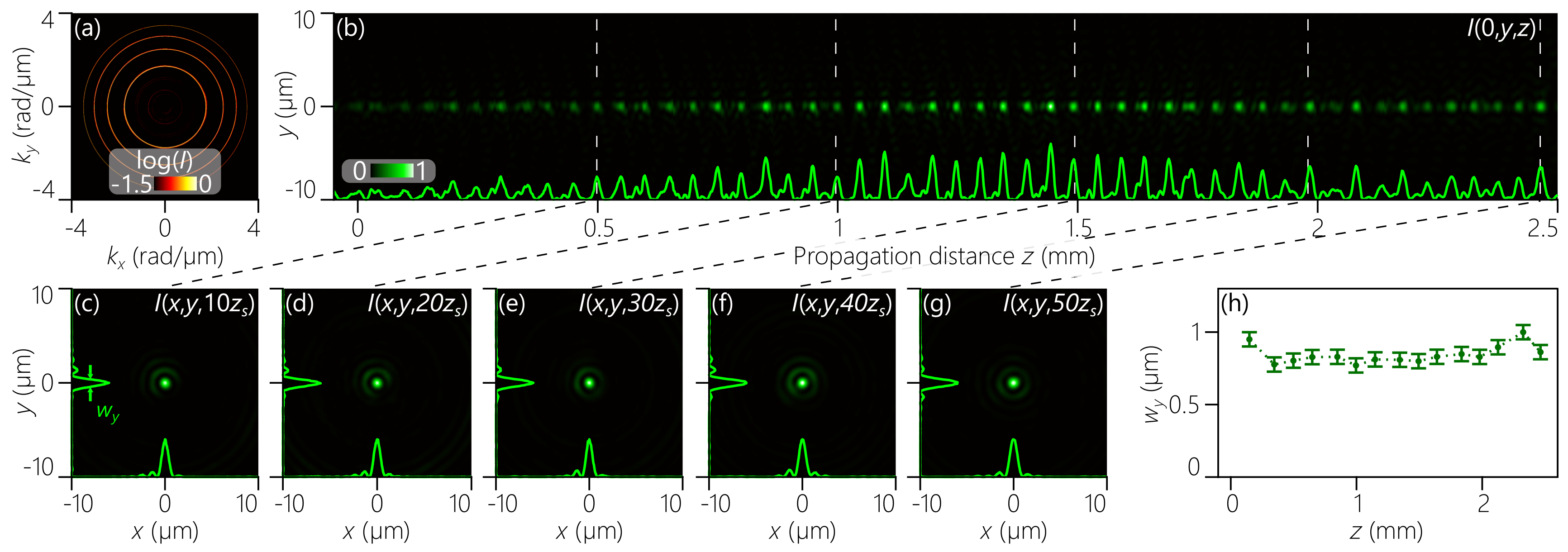}
  \end{center}
  \caption{\textbf{Sub-micron spot array from the MS with $N\!=\!4$ ($z_{\mathrm{s}}\!=\!50$~$\mu$m, NA~$=\!0.29$).} (a) Measured Fourier-plane intensity (logarithmic scale) displaying four Montgomery rings. (b) Measured axial intensity $I(0,y,z)$; the green curve is the on-axis intensity, and $z\!=\!0$ lies 0.56~mm behind the MS. (c-g) Transverse intensity $I(x,y,jz_{\mathrm{s}})$ at $j\!=\!10$, 20, 30, 40, and 50, with line profiles through the spot center. (h) Transverse FWHM $w_{y}$ along the propagation; error bars are the measurement bounds.}
  \label{fig:MS4}
\end{figure*}

In two transverse dimensions, Eq.~\ref{Eq:SelfImaging} applies to every azimuthal harmonic of the spectrum independently (Supplementary Section~S1): the spectrum is confined to concentric rings with radii $k_{r}(n)$ given by Eq.~\ref{Eq:ExactRings} (with $k_{x}\!\rightarrow\!k_{r}$), whereas the azimuthal structure -- e.g., a spiral phase that imparts orbital angular momentum \cite{Yessenov26Optica} -- remains free. For azimuthally symmetric rings, the field is a superposition of Bessel beams \cite{Durnin87PRL}, $\psi(r,z)\!=\!\sum_{n}a_{n}J_{0}\{k_{r}(n)r\}e^{-ik_{\mathrm{s}}nz}$, where $J_{0}(\cdot)$ is the zeroth-order Bessel function of the first kind. Its on-axis intensity coincides with that of the 1D field, so that $z_{\mathrm{s}}'$, $z_{\mathrm{par}}$, $\Delta z$, and $z_{\max}$ carry over unchanged. Moreover, because the rings sample $k_{r}^{2}$ nearly uniformly, uniform amplitudes fill the circular pupil nearly uniformly and produce an Airy-like spot of FWHM $w\!\approx\!\lambda_{\mathrm{o}}/2\mathrm{NA}$. Because the conical waves spread their energy over rings of growing circumference away from the axis, the X-shaped tails that are pronounced in 1D [Figs.~\ref{fig:Concept}(d) and \ref{fig:Samplings1D}(e,f)] are strongly suppressed in 2D [Figs.~\ref{fig:MS36}(b) and \ref{fig:MS4}(b)].

\subsection{Synthesis}

Each flat optic realizes the Montgomery rings as a superposition of conical waves: it imprints the phase of a sum of $N$ axicon transmission functions (biprisms in 1D), each of which deflects light toward the axis at the angle $\theta_{n}$ of the corresponding ring (Methods). Within the overlap region of the conical waves, the transmitted field is a superposition of Bessel beams (cosine waves in 1D) whose axial wavenumbers satisfy Eq.~\ref{Eq:SelfImaging} exactly (Supplementary Section~S5). We fabricated such phase masks on two platforms [Fig.~\ref{fig:Setup}]: TiO$_{2}$ MS composed of 700-nm-tall nanopillars on a 300-nm lattice, patterned by electron-beam lithography and atomic layer deposition [Fig.~\ref{fig:Setup}(c,d)], and a 2-inch MLD with 1-$\mu$m pixels, written by grayscale laser lithography in photoresist [Fig.~\ref{fig:Setup}(e-g)]. Three 1D MS implement the Talbot, paraxial Montgomery, and non-paraxial Montgomery samplings at NA~$\approx\!0.28$; two 2D MS implement the non-paraxial sampling with $N\!=\!36$ and $N\!=\!4$ rings at NA~$\approx\!0.27$--0.29; and the MLD implements it with $N\!=\!10$ rings at NA~$=\!0.10$ (Methods and Supplementary Section~S6). Each element is illuminated at normal incidence by a collimated beam at $\lambda_{\mathrm{o}}\!=\!532$~nm, and the synthesized field is characterized both in real space, by scanning a camera along $z$ axis, and in Fourier space, by imaging its spatial spectrum [Fig.~\ref{fig:Setup}(a,b)]. For the MS, a $10\times$ relay magnifies the field behind the sample, and the zeroth diffraction order is blocked in an intermediate Fourier plane; for the MLD, the camera scans directly behind the element (Methods and Supplementary Section~S7).

\subsection{Experimental results}

\subsubsection{Talbot, paraxial and non-paraxial sampling in one dimension}

In Fig.~\ref{fig:Samplings1D}, we compare the three 1D designs in simulation and experiment. The Fourier-plane intensity [column (i)] reveals the discrete spatial frequencies of each design -- $N_{T}=6$ spatial frequencies for the Talbot sampling and $N_{M}=38$ spatial frequencies for both Montgomery samplings -- at positions that agree with Eq.~\ref{Eq:ThreeSamplings} (Supplementary Fig.~S4). All three designs produce a line focus localized along $y$ [column (ii)], but their axial evolution [column (iii)] differs significantly. The Talbot design yields a carpet in which the intensity is distributed throughout the volume in off-axis and fractional images, as dictated by its transverse period $L\!=\!2\pi/k_{\mathrm{L}}\!\approx\!11.5$~$\mu$m [Fig.~\ref{fig:Samplings1D}(a,b)]. In contrast, both Montgomery designs localize the intensity into a sequence of foci connected by X-shaped tails. For the paraxial design [Fig.~\ref{fig:Samplings1D}(c,d)], the revivals appear short of the planes $z\!=\!jz_{\mathrm{s}}$ and broaden into aberrated foci accompanied by pronounced fringes, in both simulation and experiment -- the signatures of the period contraction and of the residual spherical aberration. Indeed, at this NA, $z_{\mathrm{par}}\!\approx\!0.62$~mm is comparable to a single self-imaging distance, and each revival advances by $\bar{n}\lambda_{\mathrm{o}}\!\approx\!10$~$\mu$m, which is comparable to the DOF. The non-paraxial design, in contrast, reproduces a sharp focus at throughout the whole propagation distance up to 1~mm [Fig.~\ref{fig:Samplings1D}(e,f)].

\subsubsection{Sub-micron spot arrays from metasurfaces}

We next implemented the non-paraxial sampling in the two 2D MS. For the MS with $N\!=\!36$, we observe 36 well-resolved Montgomery rings in the Fourier plane [Fig.~\ref{fig:MS36}(a)], whose radii agree with the design (Supplementary Fig.~S5), and the axial scan reveals revivals of a tightly localized spot every 0.5~mm [Fig.~\ref{fig:MS36}(b)]; here, $z\!=\!0$ lies 0.5~mm behind the MS. The transverse profiles at the self-imaging planes are nearly identical Airy-like spots [Fig.~\ref{fig:MS36}(c-g)] with a mean FWHM $w\!=\!0.88\!\pm\!0.05$~$\mu$m, which remains constant across the planes [Fig.~\ref{fig:MS36}(h)], and a mean DOF $\Delta z\!=\!14.3\!\pm\!2.0$~$\mu$m. Both values agree with the predictions for the effective ring amplitudes $a_{n}\!\propto\!k_{r}(n)$ of the conical-wave synthesis, $w\!\approx\!0.90$~$\mu$m and $\Delta z\!\approx\!13.5$~$\mu$m (Supplementary Section~S5). We observe self-imaging up to $\approx\!2.5$~mm behind the MS, close to the aperture-limited range $z_{\max}\!\approx\!3.5$~mm; the last revival in Fig.~\ref{fig:MS36}(b), located near $z_{\max}$, is broadened by the finite aperture, as the outermost rings leave the overlap region. Crucially, this range exceeds the paraxial validity length at this NA, $z_{\mathrm{par}}\!\approx\!0.7$~mm, by a factor of four.

\begin{figure*}[t]
  \begin{center}
  \includegraphics[width=16.4cm]{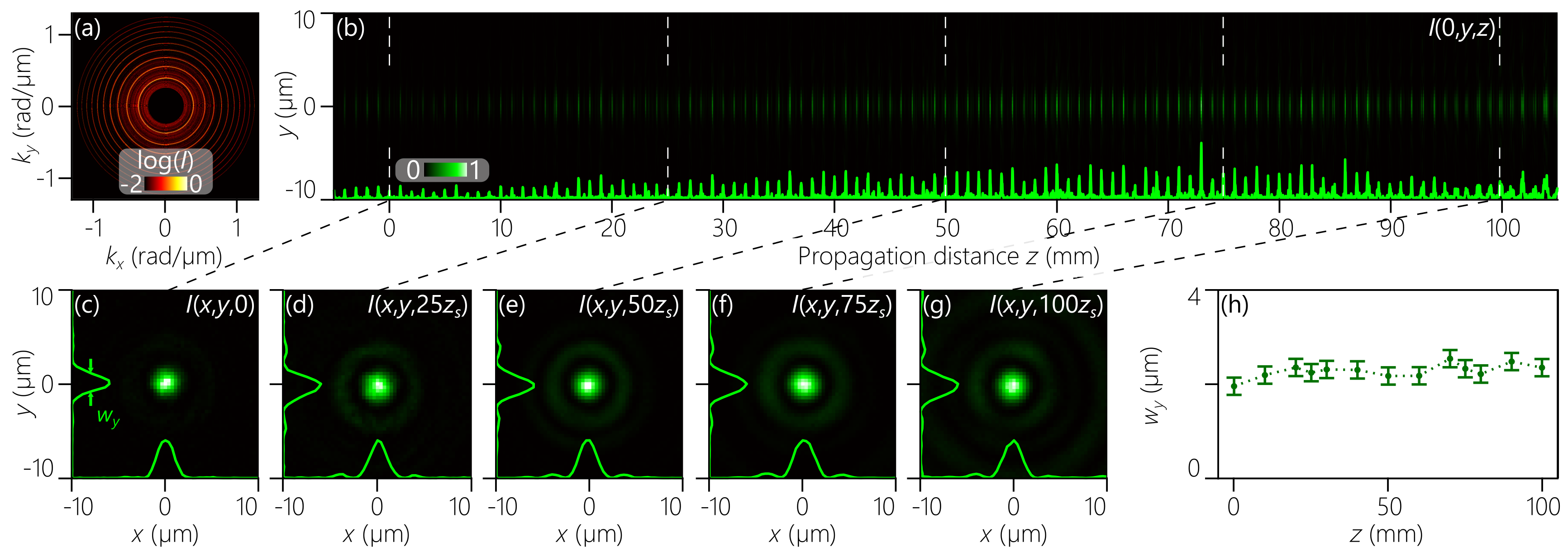}
  \end{center}
  \caption{\textbf{Long-range spot array from a 2-inch MLD ($z_{\mathrm{s}}\!=\!1$~mm, $N\!=\!10$, NA~$=\!0.10$).} (a) Measured Fourier-plane intensity (logarithmic scale) displaying ten Montgomery rings. (b) Measured axial intensity $I(0,y,z)$ with the on-axis intensity (green curve). (c-g) Transverse intensity $I(x,y,jz_{\mathrm{s}})$ at $j\!=\!0$, 25, 50, 75, and 100, with line profiles through the spot center. (h) Transverse FWHM $w_{y}$ along the propagation; error bars are the measurement uncertainties.}
  \label{fig:MLD}
\end{figure*}
\subsubsection{Extended range with a large-aperture MLD}

Reducing the self-imaging distance tenfold, the MS with $N\!=\!4$ produces a dense axial array of spots that remains observable up to $\approx\!3$~mm behind the MS ($z_{\max}\!\approx\!4.1$~mm), i.e., over more than 50 planes [Fig.~\ref{fig:MS4}(b)]. The transverse spots [Fig.~\ref{fig:MS4}(c-g)] have a mean FWHM $w\!=\!0.81\!\pm\!0.05$~$\mu$m that remains nearly constant over the full range [Fig.~\ref{fig:MS4}(h)], in agreement with the predicted $w\!\approx\!0.80$~$\mu$m. The mean DOF, $\Delta z\!=\!15.5\!\pm\!2.0$~$\mu$m, slightly exceeds the predicted 11.9~$\mu$m. Again, the observed range exceeds the paraxial validity length $z_{\mathrm{par}}\!\approx\!0.6$~mm by more than a factor of five. In contrast, the revivals of a paraxially designed element with the same parameters would drop below 80\% of their ideal peak intensity after $\approx\!14$ planes, even with an optimally rescaled period (Supplementary Table~S1). In both MS, the peak intensity of successive revivals increases over the first part of the range, as expected for conical-wave synthesis, in which the on-axis amplitude contributed by each ring grows as $k_{r}(n)\sqrt{z}$ (Supplementary Section~S5), before decreasing toward the end of the observable range.

According to Eq.~\ref{Eq:MaxRange}, the range of a Montgomery spot array can be extended by enlarging the aperture or by reducing the NA. The 2-inch MLD ($z_{\mathrm{s}}\!=\!1$~mm, $N\!=\!10$, NA~$=\!0.10$) displays ten well-resolved rings in the Fourier plane [Fig.~\ref{fig:MLD}(a) and Supplementary Fig.~S6], and revivals occur at 1-mm intervals [Fig.~\ref{fig:MLD}(b)] over $\!100$~mm behind the MLD, i.e., over more than 100 planes. The transverse spots [Fig.~\ref{fig:MLD}(c-g)] have a mean FWHM $w\!=\!2.30\!\pm\!0.37$~$\mu$m and a mean DOF $\Delta z\!=\!97.0\!\pm\!22.5$~$\mu$m, in agreement with the predicted 2.34~$\mu$m and 96~$\mu$m, and remain nearly constant along the propagation [Fig.~\ref{fig:MLD}(h)]. At this lower NA, $z_{\mathrm{par}}\!\approx\!36$~mm, which is still a factor of three below the observed range. The dependence of the observed range on the illumination aperture is analyzed in Supplementary Section~S8 and Figs.~S7 and S8.

\section{Discussion}

We have extended the Montgomery effect into the non-paraxial regime and synthesized axial arrays of sub-micron spots with flat optics. We showed that the paraxial square-root sampling of the Montgomery rings fails at high NA in two distinct ways: the self-imaging period contracts, and a residual phase equivalent to balanced spherical aberration restricts any paraxial design to a distance $z_{\mathrm{par}}$ that scales with the inverse fourth power of the NA, independently of the self-imaging distance. Equation~\ref{Eq:ParaxialLength} thus provides a simple design rule for self-imaging optics: whenever the intended range exceeds $z_{\mathrm{par}}$, which shrinks to $\approx\!65$~$\mu$m at NA~$=\!0.5$, the exact sampling is a necessity rather than a refinement (Supplementary Fig.~S1). Implementing the exact sampling with phase-only TiO$_{2}$ metasurfaces and grayscale MLD optics, we confirmed in a direct comparison at NA~$\approx\!0.28$ that only this sampling sustains self-imaging over extended distances. The 2D metasurfaces produced sub-micron spots (0.81--0.88~$\mu$m) revived over more than 3~mm, i.e., more than four times $z_{\mathrm{par}}$, including more than 50 planes separated by 50~$\mu$m, and the 2-inch MLD extended the self-imaging of 2.3-$\mu$m spots over more than 100 planes spanning over 100~mm. Compared with our holographic realization at NA~$\approx\!0.015$ \cite{Yessenov26Optica}, the spots are an order of magnitude smaller, and the self-imaging distances and DOFs are two to three orders of magnitude shorter.

The number of revivals that a single element can produce is limited only by its SBP. The number of resolvable axial cells, each one DOF long, is proportional to the product of the aperture and the NA -- about one seventh of the number of resolvable transverse spots across the aperture -- whereas the number of rings merely determines how these cells are partitioned into revivals (Supplementary Section~S4). Because this product is conserved by imaging optics, demagnifying a low-NA field shortens its range without adding cells. A large range at high NA therefore requires an element with both fine pixels and many of them. The 8-$\mu$m pitch of the SLM used in Ref.~\citenum{Yessenov26Optica} restricts NA to $\lesssim\!0.03$, whereas the MS and the MLD support NA up to $\approx\!0.9$ and $\approx\!0.27$, and provided $\approx\!300$--400 and $\approx\!2800$ resolvable axial cells, respectively.

The Montgomery field belongs to a broader family of superpositions of Bessel beams with equally spaced axial wavenumbers, which includes frozen waves \cite{ZamboniRached04OE,Vieira12OL} and metasurfaces that structure light along the propagation direction in the paraxial regime \cite{Dorrah2021NP}. Our results show that such superpositions can be realized at high NA, provided that the axial wavenumbers are sampled exactly. Compact, passive elements that produce axial arrays of sub-micron spots may serve multi-plane microscopy \cite{Beaulieu2020NatMet}, three-dimensional optical trapping of particles and atoms \cite{Barredo18Nature,Schlosser2023PRL,Holman26Nature}, and parallel laser processing \cite{Saha19Science}. Combined with the overlay functions demonstrated previously \cite{Yessenov26Optica}, the approach also opens a route to high-NA revivals of structured beams and to transverse arrays of Montgomery carpets that form three-dimensional lattices of foci.

Three extensions are particularly promising. First, centimeter-scale metasurfaces \cite{Park2019ACS,sacchi2025silica} comprising $\gtrsim\!10^{9}$ pixels would provide $\approx\!1600$ resolvable axial cells at NA~$\approx\!0.3$, i.e., hundreds of sub-micron revivals extending over more than a centimeter. Second, because the self-imaging condition constrains only the axial wavenumbers, the approach extends directly to vectorial fields: polarization-engineered metasurfaces \cite{Dorrah2021NP} could synthesize, for example, revivals of radially polarized spots with a strong longitudinal component, or spot arrays whose polarization changes from one revival to the next. Finally, the peak intensity of the revivals varies along the propagation [Figs.~\ref{fig:MS36}(b) and \ref{fig:MS4}(b)], which is intrinsic to a single phase-only surface (Supplementary Section~S5). Uniform revivals, which are essential for optical traps \cite{Barredo18Nature,Schlosser2023PRL}, require control of both amplitude and phase, either with a single surface that modulates both \cite{arrizon2007pixelated} or with two phase-only surfaces -- a bilayer metasurface \cite{dorrah2025free}, a metasurface combined with an MLD, or a pair of MLDs -- in which the first redistributes the intensity and the second imprints the required phase.

\section{Methods}

\subsection{Design}

To implement Eq.~\ref{Eq:ExactRings} with a single passive element, we realize each Montgomery ring as a conical wave. The target field in the plane of the flat optic is
\begin{equation}\label{Eq:DesignField}
\psi_{\mathrm{d}}(x,y)=\sum_{n=1}^{N}\exp\{-ik_{r}(n)\varrho(x,y)\},
\end{equation}
where $\varrho\!=\!|y|$ for 1D designs and $\varrho\!=\!\sqrt{x^{2}+y^{2}}$ for 2D designs. Each term is the transmission function of an axicon (a biprism in 1D) that deflects light toward the axis at the angle $\theta_{n}$, with $\sin{\theta_{n}}\!=\!k_{r}(n)/k_{\mathrm{o}}$, so that, within the overlap region of the conical waves, the field behind the element is a superposition of Bessel beams $J_{0}\{k_{r}(n)r\}e^{ik_{z}(n)z}$ (cosine waves in 1D) with $k_{z}(n)\!=\!k_{\mathrm{o}}\cos{\theta_{n}}$ \cite{Durnin87PRL,McGloin05CP}. We retain only the phase of the design field, $\Phi(x,y)\!=\!\arg\{\psi_{\mathrm{d}}(x,y)\}$, which yields a phase-only element without amplitude modulation. A stationary-phase analysis (Supplementary Section~S5) shows that each conical wave contributes to the axis with precisely the axial wavenumber $k_{z}(n)$, so that the prescribed period is preserved, and with an amplitude that scales as $k_{r}(n)\sqrt{z}$ in 2D, whereas the amplitudes of the tilted plane waves in 1D are independent of $k_{r}(n)$ and $z$. The effective ring amplitudes of the 2D designs, $a_{n}\!\propto\!k_{r}(n)$, thus weight the outer rings slightly more than in the uniform case considered above, and the peak intensity of the revivals grows with $z$ within the overlap region.

We designed three 1D phase masks with $z_{\mathrm{s}}\!=\!500$~$\mu$m and NA~$\approx\!0.28$ over apertures of $2.5\!\times\!0.25$~mm$^{2}$ to compare the three samplings directly: Talbot ($N_{\mathrm{T}}\!=\!6$), paraxial Montgomery ($N\!=\!38$), and non-paraxial Montgomery ($N\!=\!38$). For the 2D spot arrays, we designed two MS based on the non-paraxial sampling, which we identify by their number of rings. The MS with $N\!=\!36$ has $z_{\mathrm{s}}\!=\!500$~$\mu$m, NA~$=\!0.27$, and an aperture of $2.0\!\times\!2.0$~mm$^{2}$, for which $z_{\max}\!\approx\!3.5$~mm; the MS with $N\!=\!4$ has a tenfold shorter $z_{\mathrm{s}}\!=\!50$~$\mu$m, NA~$=\!0.29$, and an aperture of $2.5\!\times\!2.5$~mm$^{2}$, for which $z_{\max}\!\approx\!4.1$~mm. Despite their tenfold different self-imaging distances, the two MS have nearly equal paraxial validity lengths, $z_{\mathrm{par}}\!\approx\!0.7$ and 0.6~mm, respectively, as anticipated by Eq.~\ref{Eq:ParaxialLength}. Finally, to explore long ranges, we designed an MLD with $N\!=\!10$ rings, $z_{\mathrm{s}}\!=\!1$~mm, and NA~$=\!0.10$ over a 2-inch (50.8-mm) aperture, for which $z_{\mathrm{par}}\!\approx\!36$~mm. The design parameters of all samples are summarized in Supplementary Section~S6 (Table~S4).

\subsection{Fabrication}

The MS consist of 700-nm-tall TiO$_{2}$ nanopillars on glass, fabricated by electron-beam lithography and atomic layer deposition \cite{Dorrah2022Science} [Fig.~\ref{fig:Setup}(c)]. A positive-tone electron-beam resist (ZEP) was patterned to define the pillar geometry, the openings were filled with TiO$_{2}$ by atomic layer deposition, the TiO$_{2}$ overlayer was removed by reactive-ion etching, and the remaining resist was stripped, leaving free-standing pillars whose lateral dimensions encode the local phase. The 2D MS are composed of square pillars with side lengths of 130--220~nm on a 300-nm lattice [Fig.~\ref{fig:Setup}(d)]. The MLD was fabricated by grayscale laser lithography in an $\approx\!3$-$\mu$m-thick S1813 photoresist layer on a 3-inch glass wafer, with $1\!\times\!1$-$\mu$m$^{2}$ pixels and a maximum relief depth of 2.45~$\mu$m \cite{Meem20Optica,Banerji19Optica} [Fig.~\ref{fig:Setup}(e-g)]; the grayscale exposure was calibrated against the developed depth to convert the designed relief into an exposure pattern. Fabrication details, SEM images of the MS, and profilometry of the MLD are provided in Supplementary Section~S6 and Figs.~S2 and S3.

\subsection{Optical characterization}

We characterize each flat optic in real space and in Fourier space with the setups depicted in Fig.~\ref{fig:Setup}(a,b). A continuous-wave laser at $\lambda_{\mathrm{o}}\!=\!532$~nm is expanded to a beam diameter of $\approx\!25$~mm (and spatially filtered for the 2D samples), and an iris defines the illuminated area of the flat optic at normal incidence. For the MS [Fig.~\ref{fig:Setup}(a)], a microscope relay comprising an objective with NA~$=\!0.3$ and a tube lens magnifies the field behind the MS $10\times$, and a beam splitter directs it into two arms. In the real-space arm, a $4f$ system blocks the zeroth diffraction order in its Fourier plane, and a camera equipped with a second objective ($\approx\!5\times$) is mounted on a motorized stage that scans the relayed volume. Because the longitudinal magnification of the relay is 100, the stage steps correspond to axial steps of 2.7~$\mu$m (1D) and 2.0~$\mu$m (2D) behind the MS. In the Fourier-space arm, a demagnifying relay with a second zeroth-order block and a Fourier lens image the spatial spectrum onto a second camera. For the MLD [Fig.~\ref{fig:Setup}(b)], the beam is further expanded fivefold, and an iris defines a 2-inch illumination aperture; the camera with its objective ($\approx\!5\times$) scans directly behind the MLD in steps of 12.5~$\mu$m, and a lens placed behind the MLD forms the Fourier plane on the same camera. After calibrating the magnifications with a resolution target and correcting the transverse drift, we extract the transverse FWHM $w$ and the axial FWHM $\Delta z$ of each revival, with conservative bounds set by the spatial sampling and the stage accuracy (Supplementary Section~S7). Throughout, the origin $z\!=\!0$ of the plotted axial scans marks the onset of the measured intensity, i.e., the first recorded revival.

\subsection*{Data availability}
The data that support the findings of this study are available from the corresponding author upon reasonable request.

\section*{Acknowledgments}
Authors thank Apratim Majumder for guidance on the optical measurements of MLD. Work at Harvard University was supported by the ONR MURI program, under award N00014-20-1-2450, and by the Air Force Office of Scientific Research (AFOSR) under award FA9550-22-1-0243. Work at the University of Utah was supported by Office of Naval Research (ONR) N000142512122 and N000142212014; National Science Foundation (NSF) 2229036. Work at UCF was supported by the US Office of Naval Research (ONR) under award N00014-17-1-2458, and the ONR MURI program under award N00014-20-1-2789. Work at LANL was supported by Los Alamos National Laboratory LDRD program under grant 20251140PRD1. This work made use of CNS Facility at Harvard University and the University of Utah Nanofab Cleanroom and the Nanofab EMSAL shared facilities of the Micron Technology Foundation Inc. Microscopy Suite sponsored by the John and Marcia Price College of Engineering, Health Sciences Center, Office of the Vice President for Research.

\section*{Author contributions}
M.Y. conceived the concept, designed the experiment, and designed the phase masks. O.dV. and A.X. performed the simulations and the experiment, collected the data, and analyzed them with assistance from M.Y. A.P. and M.Y. designed the metasurfaces, and Y.W. and D.C. fabricated them. M.Y. formulated and performed the theoretical analysis with assistance from L.A.H. S.S. fabricated the multi-layer diffractive optics. R.M., A.F.A and F.C. supervised the project. All authors read, discussed, and approved the final manuscript.

\section*{Conflict of interest}
R.M. has financial and leadership interest in Oblate Optics, Inc. F.C. is a co-founder of Metalenz Inc. and has a financial interest in the company. The remaining authors declare no conflict of interest. 

\noindent Supplementary Information accompanies this manuscript.

\bibliography{Montgomery_1}

\end{document}